\documentclass[fleqn,usenatbib]{mnras}

\usepackage{newtxtext,newtxmath}

\usepackage[T1]{fontenc}

\DeclareRobustCommand{\VAN}[3]{#2}
\let\VANthebibliography\thebibliography
\def\thebibliography{\DeclareRobustCommand{\VAN}[3]{##3}\VANthebibliography}

\usepackage{graphicx}	
\usepackage{amsmath}	
\usepackage{tabularx}
\usepackage{supertabular}

\title{PUSHCHINO MULTIBEAMS PULSAR SEARCH. XII. CATALOGUE OF ROTATING RADIO TRANSIENTS}

\author[S.A. Tyul'bashev et al.]{
S.A. Tyul'bashev $^{1}$\thanks{E-mail: }
E.A. Brylyakova,$^{1}$
M.A. Kitaeva,$^{1}$
G.E. Tyul’basheva,$^{2}$
\\
$^{1}$ Pushchino Radio Astronomy Observatory, Astro Space Center, Lebedev Physical Institute, Russian Academy of Sciences, Pushchino, 142290 Russia \\
$^{2}$ Institute of Mathematical Problems of Biology RAS (IMPB RAS) brunch of Keldysh Institute
of Applied Mathematics of Russian Academy of Sciences, \\ Pushchino, Moscow reg., 142290 Russia \\
}

\date{2026}

\pubyear{2026}

\begin{document}
\label{firstpage}
\maketitle

\begin{abstract}
A catalog has been compiled of 123 rotating radio transients (RRATs) detected in observations
made with the Large Phased Array (LPA). Of these, 94 transients were discovered for the first
time at LPA, and 24 transients were confirmed in observations with other radio telescopes. LPA
search for pulses from 51 RRATs discovered in the decimeter range using various instruments was
carried out. Pulses were found in 27 transients. For all RRATs, estimates (or upper estimates) of
the peak flux density ($S_p$) and the half-width of the strongest pulses ($W_{50}$) have been made, and
dispersion measures (DM) have been refined. The paper shows the main differences between the
transients detected at the LPA in the meter wavelength range and the transients presented in the
most comprehensive RRATalog transient catalog to date in the decimeter wavelength range.
\end{abstract}

\begin{keywords}
pulsar; rotating radio transients (RRAT); giant pulses; catalog
\end{keywords}



\section{Introduction}

Rotating radio transient (RRATs) were discovered in 2006 in archival data from the 64‑meter telescope in Parkes (\citeauthor{McLaughlin2006}, \citeyear{McLaughlin2006}). They were observed as irregularly appearing scattered pulses arriving at the antenna first at a high frequency and then at a low frequency, with time intervals between them ranging from minutes to hours. The observed number of pulses was such that it was possible to estimate the periods for 10 out of 11. Open RRATs and, for three transient processes, find the timing solution. The periods of the transient processes varied from fractions of a second to seconds, which indicated the pulsar nature of the RRAT.

The first searches for RRATs were conducted using archival data; later, the search for transient pulses was incorporated into the data processing programs of new surveys aimed at searching for pulsars. During the searches, about 400 RRATs were detected (see, for example, the RRATalog catalogs:
https://rratalog.github.io/rratalog/ (\citeauthor{Agarwal2026} \citeyear{Agarwal2026}); ATNF: http://www.atnf.csiro.au/people/pulsar/psrcat/;
GPPS: http://zmtt.bao.ac.cn/GPPS/ (\citeauthor{Han2025} \citeyear{Han2025}); PUMPS https://bsa-analytics.prao.ru/en/project/about/). That is, the known number of RRATs at present is approximately 10 times smaller than the number of canonical pulsars in the known ATNF catalog (\citeauthor{Manchester2005} \citeyear{Manchester2005}). At the same time, it is expected that the total number of RRATs may be twice as large as the number of ordinary pulsars (\citeauthor{Keane2008} \citeyear{Keane2008}).

It is obvious that detecting pulsars and transients using the same radio telescope involves varying degrees of complexity. When searching for pulsars, it is possible to sum up the data, taking into account the supposed period, and the longer the observation duration, the higher (proportional to the square root of the number of summed periods) the signal‑to‑noise ratio (S/N) of the resulting average profile. Thus, it is possible to search for and study pulsars whose individual pulses may initially be embedded within the noise signal. When searching for RRAT, the most important characteristic is the instantaneous sensitivity of the radio telescope. For transients, it is possible to search for and study pulses that have at least an $S/N > 5 - 6$.

There is no physical definition of rotating radio transients, except for the fact that they are pulsars. One of the empirical definitions of RRATs states that they are pulsars that are easier to detect by individual pulses than by regular pulsar radiation (\citeauthor{Keane2011} \citeyear{Keane2011}). Of course, there is a set of characteristics inherent in RRATs. The average period and the period derivative (P; $\dot P$) of RRATs are greater than those of pulsars. The average magnetic field of RRATs is greater than the average magnetic field of pulsars (see ATNF (\citeauthor{Manchester2005} \citeyear{Manchester2005}), RRATalog (\citeauthor{Agarwal2026} \citeyear{Agarwal2026})). However, we are talking specifically about average characteristics. In the ATNF catalog, you can find a number of pulsars that will have P and $\dot P$ values greater than those of any RRAT.

The search for RRATs was initiated at the Large Phased Array (LPA) radio telescope of the P.N. Lebedev Physical Institute (LPI) in 2017 (\citeauthor{Tyulbashev2017} \citeyear{Tyulbashev2017}), and to date, about 100 transients have been discovered (https://bsa-analytics.prao.ru/en/transients/rrat/). Almost all transients were found in the data from the “Pushchino Multibeam Pulsar Search” (PUMPS) survey (\citeauthor{Tyulbashev2021} \citeyear{Tyulbashev2021}, \citeauthor{Tyulbashev2023} \citeyear{Tyulbashev2023}, \citeauthor{Tyulbashev2022} \citeyear{Tyulbashev2022}, \citeauthor{Tyulbashev2024} \citeyear{Tyulbashev2024}). Since 2014, the survey has been conducted daily and around the clock in 128 beams located in the plane of the meridian (\citeauthor{Shishov2016} \citeyear{Shishov2016}, \citeauthor{Tyulbashev2016} \citeyear{Tyulbashev2016}) and covering declinations -9$^o$ < $\delta$ < +55$^o$. The observation archives span from 5 to 12 years at different declinations and have a total data volume of about 500 TB.

As noted in the papers on RRAT search, on the LPA, when the time interval during which observations are processed is increased several times, the total number of detected transients increases by tens of percent (\citeauthor{Tyulbashev2024} \citeyear{Tyulbashev2024}, \citeauthor{Eldarov2026} \citeyear{Eldarov2026}). Since the search RRAT has already been conducted at intervals of three to five years for various observed areas; no significant (multi‑fold) increase in the number of new RRATs is expected, and therefore this paper summarizes the results of the search for rotating radio transients based on papers published between 2017 and 2026.

The subsequent paragraphs examine the properties of RRATs discovered at the LPA and compare them with RRATs discovered in the decimeter wavelength range. A catalog of transients detected in Pushchino has been compiled.

\section{RRATS CATALOG}

The search for RRATs in the monitoring data of the LPA was carried out several times. Different
processing time intervals were selected, a different set of declinations was taken, different recording devices were used, and search and processing programs were changed (see links to original papers on our website  https://bsa-analytics.prao.ru/en/transients/rrat/).

In this study, we reprocessed the archival data across the entire available observation interval, i.e., we conducted a re‑search in the direction of previously detected RRATs. The extracted source characteristics were evaluated uniformly: P, if it could be determined, DM, the peak flux density of the strongest pulse ($S_p$), the half‑width of the strongest pulse profile ($W_{50}$), and the distance to the transient (Dist), determined using the electron density distribution model from \citeauthor{Ocker2026} \citeyear{Ocker2026}.

The RRAT period was determined using various methods. In the first method, transients were considered for which 2 or more pulses were observed during a single observation session lasting approximately 3.5 minutes. The greatest common divisor was calculated between all time intervals (the gaps between pulses), and it was presented in our original works as the RRAT period. The actual period may be an integer multiple of this value.

In the second method, the maximum was determined in each detected pulse, and all the detected pulses were added together after aligning the maxima. This resulted in a pseudoprofile. This pseudoprofile will be similar to the average profile for single‑component pulses. As shown in \citeauthor{Brylyakova2026} \citeyear{Brylyakova2026}, this method made it possible to refine the periods of two transients (they turned out to be twice as short as in the original studies) and, for the first time, to obtain an estimate of the period for a transient for which no such estimate had previously been obtained.

The methods of estimating periods are not interchangeable. To apply the first method of estimating the period, it is necessary that two or more impulses be observed in one observation session. At the same time, the sensitivity achieved in observations is not so important. That is, the method can work for pulsars with a very high degree of nulling. The second method will be important for RRATs, which have strong impulses between there are very weak ones, the radiation of which is not detected when searching for dispersed signals. If such weak pulses exist, then when strong pulses are added, weak peaks may appear at a distance of one period, two periods, and so on from the top of the pseudoprofile (see the example in \citeauthor{Brylyakova2026} \citeyear{Brylyakova2026}).

The dispersion measure was determined based on the strongest pulses. The accuracy of DM determination depends on the S/N pulse, and since in this work the processing was carried out using all available data, we present new (refined) DM estimates. At the same time, the accuracy of the extracted DM estimate is almost everywhere better than 1 $pc/cm^3$.

The peak pulse flux density was previously determined for approximately half of the detected transients. To obtain $S_p$, the pulse S/N was estimated, and it was assumed that the Galactic background temperature in the direction of the transient was known. Subsequently, using the radiometric gain formula and the known S/N, and also incorporating antenna corrections, $S_p$ was estimated. In this work, $S_p$ estimates for the strongest RRAT pulses found across the entire available observation interval were made using calibration sources. The $S_p$ values obtained using calibration sources and using the width of the noise track may differ.

After refining the DM value, the dispersion‑compensated pulses became narrower and higher, and their half‑width changed. The new $W_{50}$ values may differ from those given in the original papers.

When organizing the work, we used RRATalog (\citeauthor{Agarwal2026} \citeyear{Agarwal2026}), which is a catalog of RRATs. The check showed that this catalog contains a number of sources that, based on their coordinates, fall within the sky areas we studied, but were not detected by us in a blind search.

\begin{figure*}
\begin{center}
	\includegraphics[width=0.8\textwidth]{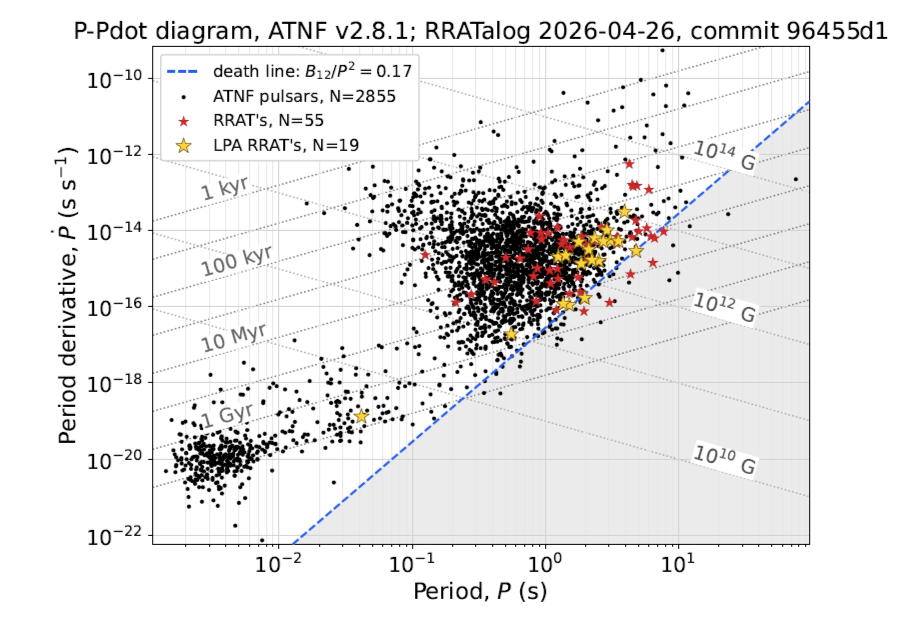}
    \caption{The dependence P - $\dot P$. The horizontal scale shows the period in seconds, and the vertical scale shows the derivative of the period.}
    \label{fig:pic1}
\end{center}
\end{figure*}

Sensitivity in the search for dispersed signals decreases sharply with increasing DM, and when searching for new transients on the LPA, not a single transient with DM > 100 $pc/cm^3$ has yet been detected. Therefore, from RRATalog for targeted search RRATs previously detected in other surveys were selected from sources with DM< 100 $pc/cm^3$. To search for these transients, the detection criterion was lowered to S/N > 6. At the same time, during our early searches, the detection criterion was usually set as S/N > 7. The transients detected in this way were not included in the further analysis, but the data for them are listed in the catalog after the double line.

All transients are listed in Appendix A. For each source published on the catalog website (https://bsa-analytics.prao.ru/en/transients/pulsars/), we provide the source name given at the time of its discovery, and, separated by a slash, other names of the source. Columns 2–3 of the table in Appendix A contain the period (P) and dispersion measure (DM) estimates obtained by us, and, separated by a slash, more precise values from RRATalog or ATNF. If the period value is marked with an "*", the timing (\citeauthor{Agarwal2026} \citeyear{Agarwal2026}, \citeauthor{Eldarov2026} \citeyear{Eldarov2026}) has been applied to this transit. Next, in columns 4–5 of the catalog, the values of $S_p$ and $W_{50}$ are provided. Column 6 shows the number of detected pulses; column 7 shows the distance to the transient, determined using the NE2025 model (\citeauthor{Ocker2026} \citeyear{Ocker2026}). The last column contains a reference to the paper with the first publication based on the source. In this column, references to works in which the Pushchino transients have been confirmed are provided using the slash symbol. In the part of the catalog provided after the double line, the last column contains references to papers related to the first detection of the transient.

In this paper, we do not provide the dynamic spectra of the detected transients. For almost all sources detected in Pushchino, the spectra were presented in the original papers. We have placed the dynamic spectra of all detected transients, including the spectra of sources discovered by other authors, in the online version of the catalog provided in Appendix A to this paper.

As already mentioned in the Introduction, searching for RRATs is a search for dispersed signals. Exactly the same dispersed pulses are observed from ordinary pulsars. During the search and compilation of a list of RRAT candidates, we do not know ‘a priori’ what has been detected. It could be a new transient, a known pulsar, a pulsar observed in a side lobe, or dispersed interference. To identify the nature of the detected source, a lengthy analysis is carried out.

Interference is usually easy to track. LPA is a meridian instrument, and any source that falls within the antenna’s field of view can be observed once per day. Observations are carried out in multi‑beam mode. The beams are aligned in the meridian plane. Interference is of terrestrial origin and is visible in many beams simultaneously. Unlike interference, a signal coming from a transient or pulsar can be observed only in two adjacent beams of the antenna. If repeated pulses are observed on other days, their passage through the meridian is time‑shifted due to the mismatch between the stellar time and UT time scales, and this serves as additional evidence of the extraterrestrial origin of the signal.

Known pulsars are identified relatively easily. Indeed, the coordinates, P, and DM of pulsars are known. For a candidate for a new transient, the coordinate is known with an accuracy of 1–2 minutes, and the DM is known with an accuracy no worse than a few $pc/cm^3$. A search in the ATNF catalog makes it possible to identify the pulsar from which the observed pulse came. In addition, almost all pulsars emit multiple pulses, which makes it possible to estimate the period of the observed source and reliably identify the pulsar.

Identifying a transient with a known pulsar observed in a side lobe is a technically challenging task. Figure 2 from  \citeauthor{Tyulbashev2021} \citeyear{Tyulbashev2021} shows that pulsars can produce a whole field of side lobes both in right ascension and declination. The study demonstrates that up to 80\% of all detected pulsed signals are reflections of several strong pulsars observed in the side lobes of the LPA. Sometimes, pulsar pulses are observed at right ascensions that differ from the true right ascension by several hours. If one or more pulses are found during the search, we have only the pulse coordinates and DM. The dispersion measure of the pulse, due to the narrow bandwidth of the LPA receiver, which is 2.5 MHz, is determined by modern standards with very low accuracy. This leads to the situation where the ATNF catalog may contain dozens or even hundreds of pulsars whose DM matches, within the margin of error, the DM of a candidate for a new RRAT.

The only indirect way to identify the side lobe is that the observed signal from the source in the side lobe is tens of times smaller than in the main lobe. As shown in \citeauthor{Tyulbashev2018} \citeyear{Tyulbashev2018}, the weakest pulses that can be detected in observations have a flux density of about 2 Jy. In the far side lobes, the pulse energy drops to 1–2\% of the pulse energy in the main lobe. That is, for the pulsar’s pulses to be observed in the far side lobes of the antenna and still have an S/N of 7, the energy of the pulse observed in the main lobe must be $2/(0.01-0.02) = 100-200$ Jy. There are very few pulsars that can emit such strong pulses. In paper \citeauthor{Tyulbashev2018} \citeyear{Tyulbashev2018}, which deals with the processing of monthly observations of the LPA, out of 46 pulsars found at declinations from $-9^o$ to +42$^o$, only four (J0837+0610; J0953+0755; J1136+1551; J1239+2453) had peak pulse flux densities greater than 100 Jy. Therefore, formally, it is sufficient to assess the possible contribution to the distant side lobes from a relatively small number of strong pulsars. However, in practice, this poses difficulties.

When processing the data, we separately monitored DM transients that exhibited few pulses and could be reflections of a strong pulsar in distant side lobes. Nevertheless, we cannot completely rule out the possibility that the final catalog may contain "new" transients that are actually known pulsars observed in side lobes. This point is important given the results presented in the next section.

\begin{figure*}
\begin{center}
	\includegraphics[width=0.8\textwidth]{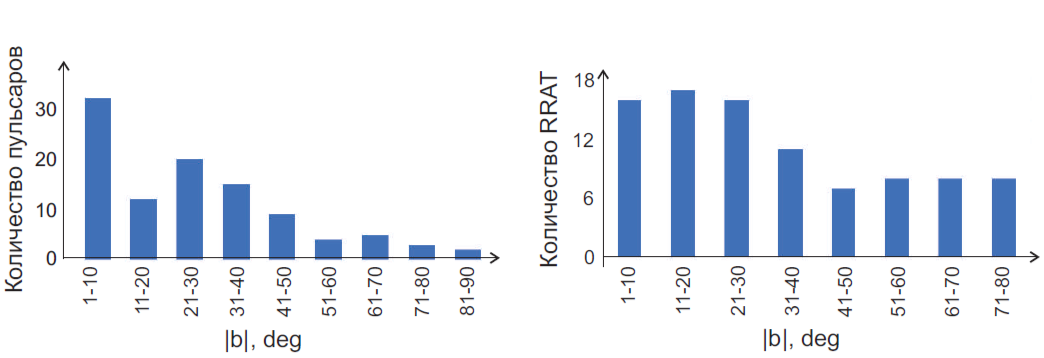}
    \caption{The number of observed RRATs (right panel) and pulsars found using dispersed pulses (left panel) as a function of galactic latitude.}
    \label{fig:pic2}
\end{center}
\end{figure*}

\section{RESULTS AND ANALYSIS}

The search for RRATs in the PUMPS survey data has been carried out more than 10 times (see the links in the online version of the transient catalog https://bsa-analytics.prao.ru/en/transients/rrat/), and the characteristic properties of transients found in the meter wavelength range have been noted in various works. In the decimeter wavelength range, there is only one work that can be used to compare transients in the two ranges. The work was carried out on FAST, and it discusses the detection of 76 RRAT (\citeauthor{Zhou2023} \citeyear{Zhou2023}). Below, we summarize the results of our search and compare them with the results of FAST.

In total, Appendix A presents 123 RRATs for which dispersed pulses were detected, as well as 24 RRATs with coordinates falling within the PUMPS survey field, the emission of which has not been recorded. Of these, 94 RRATs were discovered for the first time in our observations. The dispersed pulses of 84 RRATs were found at declinations from $-9^o$ to +42$^o$ using the same method as the pulses of 103 pulsars, within the same processed date range. The samples of RRATs and pulsars are similar in terms of the number of objects and can be compared.

The periods of RRATs are longer than those of ordinary pulsars, which was already noted in the paper on their discovery (\citeauthor{McLaughlin2006} \citeyear{McLaughlin2006}). We obtained median estimates of the periods of transients from the RRATalog (P = 1.7 s), which includes part of the transients discovered in Pushchino, as well as transients discovered at FAST (P = 1.5 s) (\citeauthor{Zhou2023} \citeyear{Zhou2023}) and PUMPS transients (P = 1.9 s). How significant is the difference between the period estimates in observations at 1.25 GHz (FAST) and 111 MHz (LPA) is unclear, as it cannot be ruled out that the periods of some of the transients found in Pushchino may be a whole number of times shorter, and this could lead to a decrease in the median value of the period. At the same time, the median value of the period, determined for canonical slow (P > 100 ms) pulsars, is approximately 0.6 s across the entire ATNF catalog.

For various transients, the pulse energy distributions (\citeauthor{Brylyakova2026} \citeyear{Brylyakova2026}) are the same as those for ordinary pulsars (\citeauthor{Mickaliger2018} \citeyear{Mickaliger2018}): lognormal, lognormal with a power-law tail, and power-law. However, it should be noted that the power-law pulse energy distribution for RRATs was found only in the Pushchino observations at a frequency of 111 MHz. The distributions RRATs by energy, constructed using data from the decimeter wavelength range, are lognormal and lognormal with a power‑law tail (see the references in \citeauthor{Brylyakova2026} \citeyear{Brylyakova2026}).

\begin{figure*}
\begin{center}
	\includegraphics[width=0.6\textwidth]{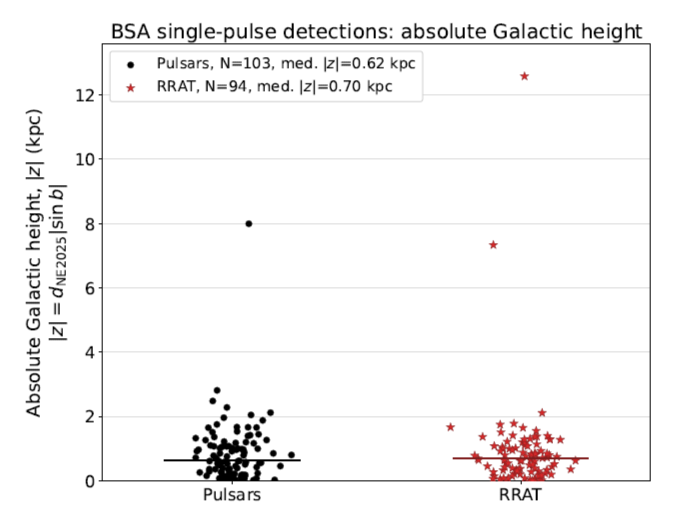}
    \caption{The height of pulsars and RRAT (in modulus) relative to the Galactic plane. The horizontal lines crossing the points indicate the median height value.}
    \label{fig:pic3}
\end{center}
\end{figure*}

In \citeauthor{Brylyakova2026} \citeyear{Brylyakova2026}, it was proposed to construct pseudo‑profiles of transients. To do this, the maximum was determined for the found pulses, and the pulses were added based on the aligned maxima. It turned out that for a number of transients, weak peaks appear at a distance equal to the period, to the left and right of the accumulated “average” profile. This pseudo‑profile analysis was carried out for 16 RRATs, and it turned out that $\geq$ 56\% of the transients found in Pushchino are ordinary pulsars with unusually strong individual pulses, while $\leq$ 44\% are similar to pulsars with nulling. At the same time, according to the data presented in \citeauthor{Zhou2023} \citeyear{Zhou2023} on transients detected by FAST, the corresponding ratios are 35\% and 65\%. That is, the fractions of transients belonging to different types of pulsars do not match.

It is unclear what accounts for the difference between the transient samples obtained in the decimeter and meter wave ranges. The fundamental difference in obtaining these samples lies in the fact that the instantaneous sensitivity of the FAST radio telescope when searching for pulsed radiation is approximately an order of magnitude higher than that of the LPA radio telescope. If, in general, the flux density of pulsars with strong single pulses, observed against the background of weak pulses, is lower than that of pulsars with nulling, the ratio in the observed samples may change.

On the other hand, in \citeauthor{Zhou2023} \citeyear{Zhou2023}, with a large number of transients discovered at FAST, no candidates for pulsars with giant pulses were found, while among the transients found at LPA (\citeauthor{Tyulbashev2021} \citeyear{Tyulbashev2021}, \citeauthor{Eldarov2026} \citeyear{Eldarov2026}, \citeauthor{Brylyakova2021} \citeyear{Brylyakova2021}), pulses with $S_p$ ranging from tens to thousands of times greater than $S_p$ in the average profile have been found (See sources J0139+33, J0157+6212, J0218+4232, J0640+07, J1005+30, J1132+25, J1336+33, J1816+4510, J1910+5655, J2215+5135, J2337+6151, J2354+6155). That is, at low frequencies, in addition to pulsars with individual strong pulses and pulsars with nulling, there appears to be a proportion of pulsars with giant pulses.

Some Pushchino RRATs exhibit very long periods of emission gaps, during which no pulses are recorded over multi‑month intervals (\citeauthor{Tyulbashev2021a} \citeyear{Tyulbashev2021a}, \citeauthor{Smirnova2022} \citeyear{Smirnova2022}) (for example: J1132+25, J1336+33), while pulses are emitted regularly the rest of the time. A similar result was observed during the timing of RRAT (\citeauthor{Andrianov2026} \citeyear{Andrianov2026}), where some RRATs (for example: J0534+3407, J0640+0744) showed no pulses over an interval of more than a year.

The hypothesis that RRATs are pulsars with nulling is one of the main hypotheses about the nature of RRATs (\citeauthor{Zhou2023} \citeyear{Zhou2023}, \citeauthor{Zhang2007} \citeyear{Zhang2007}). Nulling is a well‑known phenomenon of pulse omission in pulsars (\citeauthor{Backer1970} \citeyear{Backer1970}). Only a small number of pulses are detected in transients, while most pulses are absent. However, the concept of "nulling" seems to be of little applicability to some transients found in Pushchino. During the search for RRATs, transients were detected that exhibited a single pulse over the entire observation interval, which currently corresponds to 200 hours for each point in the sky.

It can be assumed that systematic errors exist in the determination of nulling. For example, we register a single pulse from a transient because the sensitivity of the LPA is insufficient to detect weaker pulses. In this case, when the sensitivity is increased, nulling will decrease, but we cannot know about this. Another example: we incorrectly identify weak transients that are actually a manifestation of a strong pulsar observed in the side lobe of the antenna. As noted above, we cannot completely rule out the possibility of such cases. However, there is an example of the transient J1312+39 (\citeauthor{Tyulbashev2023} \citeyear{Tyulbashev2023}), which has been observed to emit only 3 pulses over a total of 200 hours of observation. All of its pulses are strong. The peak flux density of the strongest pulse is 60 Jy, and that of the weakest pulse is $S_p > 10$~Jy. That is, for this RRAT, we cannot say that there is insufficient sensitivity or that a strong pulsar is manifesting in the side lobe of the LPA. If the period of this transient is P = 2 s, then we see only one pulse out of 120,000, and its nulling is greater than 99.999\%. Therefore, the enormous nulling and, at least, 50–100 hours between the recorded pulses is an observational fact.

Another difference between RRATs detected in the decimeter and meter ranges is that there are sources that were identified as ordinary pulsars in the LPA, and their regular emission is recorded, while in the decimeter range these sources are RRATs (for example: J0301+2052 (\citeauthor{Agarwal2026} \citeyear{Agarwal2026})). This situation seems strange, because while the possible transition from an RRAT in the decimeter range to a pulsar in the meter range is discussed in \citeauthor{Deneva2009} \citeyear{Deneva2009} (an example from our observations of J1538+2345), the opposite situation is not clear.

For 19 RRAT, timing was performed (\citeauthor{Agarwal2026} \citeyear{Agarwal2026}, \citeauthor{Manchester2005} \citeyear{Manchester2005}, \citeauthor{Andrianov2026} \citeyear{Andrianov2026}, \citeauthor{McKenna2024} \citeyear{McKenna2024}, \citeauthor{McEwen2020} \citeyear{McEwen2020}, \citeauthor{McKenna2026} \citeyear{McKenna2026}), and we can construct the P - $\dot P$ dependence.  Fig.~\ref{fig:pic1} shows that RRAT from RRATalog form a cloud of points that is generally closer to the death line than ordinary pulsars. At the same time, RRAT detected on the LPA are generally closer to the death line.

If we consider the dependence of the number of observed pulsars and RRATs on galactic latitude, a difference is observed in the spatial distribution between pulsars detected by their pulsed emission and RRATs. This result was previously presented at a conference several years ago (\citeauthor{Tyulbashev2022a} \citeyear{Tyulbashev2022a}). At present, it is already clear that the number of new transients detected in the LPA will not increase significantly, and therefore we have again constructed the dependencies of the number of observed pulsars and transients on galactic latitude.

Fig.~\ref{fig:pic2} shows the distribution of the number of RRATs (right panel) and pulsars (left panel) as a function of galactic latitude. Since it is important for us that the samples be homogeneous, we selected sources that were processed using the same method and observed at the same time on the same sky area. That is, the sensitivity achievable in the observations was the same. To construct the histogram, we used a step of 10° in galactic latitude. Since latitude can have negative values, we used the absolute value of the latitude. That is, the value in the figure for latitudes from 0$^o$ to 10$^o$ means that all pulsars and transients with a latitude of -10$^o$ < b < +10$^o$ have been taken into account.

We checked the difference between the histograms using the Kolmogorov–Smirnov test. The maximum difference between the accumulated distributions of RRATs and ordinary pulsars in terms of galactic latitude was D = 0.140, and the corresponding p‑value was p $\simeq$ 0.125. Since p > 0.05, we can conclude that no statistically significant differences between the distributions under consideration were found. Thus, the null hypothesis that both samples belong to the same distribution by |b| cannot be rejected.

Fig.~\ref{fig:pic3} shows the median values of the heights (in modulus) of pulsars and RRATs relative to the Galactic plane. They differ slightly. For pulsars, this value is 0.62 kpc, and for RRATs, it is 0.72 kpc. We consider this difference to be insignificant.

\section{CONCLUSION}

The comparison of samples of transients detected in the meter (LPA, 111  MHz) and decimeter (FAST, 1.25 GHz) bands shows:\\
1) The median value of the periods of RRATs discovered at FAST was 1.5 s, while those discovered at LPA were 1.9 s;\\
2) Several transients discovered at LPA exhibit a power‑law distribution of pulses by energy. In other studies on RRAT, a power-law distribution was not observed;\\
3) To explain the nature of all RRATs found at FAST, two hypotheses are sufficient. Some RRATs are ordinary pulsars in which unusually strong pulses appear against the background of very weak regular radiation; another part of RRATs are pulsars with very long nulls. For RRATs detected at LPA, in addition to these two hypotheses, there is a third one. It is likely that some of the detected RRATs  are pulsars with giant pulses. These pulses are narrow relative to the average profile, and their peak flux density is more than 100 times greater than the flux density in the average profile;\\
4) On the P - $\dot P$ dependence, transients discovered in Pushchino are, on average, closer to the death line than transients discovered in the decimeter wavelength range;\\
5) A number of open transients have very long intervals of hundreds of days and years during which no pulses are detected, whereas during other observational time intervals, several to dozens of pulses per month are recorded for the same transients;\\
6) It has been shown that there are transients with a nullings greater than 99.999\%;\\
7) There are cases where a source is identified as a transient at high frequencies and as an ordinary pulsar at low frequencies. There are cases with the opposite situation, when at high frequencies the source is a pulsar and at low frequencies it is visible as a transient;\\
8) According to the Kolmogorov–Smirnov criterion, the distribution of pulsars and RRATs in terms of height above the Galactic plane is such that the samples are indistinguishable.\\

{ACKNOWLEDGMENTS}

The work was carried out at the expense of a grant Russian Science Foundation 22-12-00236-P (https://rscf.ru/project/22-12-00236/). Part of the work related to organizing observations and routine maintenance at the LPA LPI radio telescope was carried out using funds from the LPI State Budget No. FFMR-0024-0004. The work by G.E. Tyulbasheva was carried out in accordance with State Task No. FFMN-2025-0024.

\appendix
\section{ }
\label{catalog}
  
  	Notes:
  
  J0030+3757 was considered a candidate for RRAT, and up to the present moment, data on it have not been published. When preparing the paper, we conducted a new search and found more than 10 pulses from this source.
  
  When summing 2871 pulses with vertex alignment (the method is discussed in \citeauthor{Brylyakova2026} \citeyear{Brylyakova2026}), a pseudoprofile with S/N > 7 was accumulated for the transient J0139+3310. Relatively weak peaks appeared at different time distances from the peak of the profile. The strongest of them (S/N = 18.7 and 17.2) are located on both sides of the peak at a distance of 1.24928s. This distance is close to the source period (P = 1.24796 s) determined in (\citeauthor{Michilli2018} \citeyear{Michilli2018}). However, in addition to this period, the obtained pseudoprofile also reveals the periods P = 0.162406 s S/N = 4.4 and P = 0.324813 s S/N = 4.1. These “additional” periods differ from each other by a factor of 2, but they are not multiples of the 1.24928 s period. The reason for the appearance of the “additional” peaks is unclear. Perhaps there is an interpulse in the average source profile, which is reflected in the pseudo‑profile in this way.
  
  The source J0349+23 was listed in the catalog as an RRAT, described in (\citeauthor{Tyulbashev2023} \citeyear{Tyulbashev2023}), published in 2023. In the ATNF catalog, this source is listed as a pulsar and was first noted in (\citeauthor{Michilli2018} \citeyear{Michilli2018}), published in 2019. It was also independently detected as a pulsar in the LPA (published in (\citeauthor{Tyulbashev2020} \citeyear{Tyulbashev2020})). We have excluded J0349+23 from our list of RRATs.
  
  For the transients J0534+3407, J0625+1730, J0640+0744, J1848+1516, timing was carried out based on observations at LPA and at FAST ((\citeauthor{Andrianov2026} \citeyear{Andrianov2026})). The paper has been submitted to the RAA journal.
  
  The J0544+2050 source is RRAT, which was detected at 327 MHz in the survey. Arecibo and published in (\citeauthor{Deneva2016} \citeyear{Deneva2016}). There was no estimate of the period in the original paper. In our observations, after adding 5 pulses on both sides of the pseudoprofile maximum, weak signals (S/N = 2.6 - 2.7) were detected at a distance of 0.924 s.
  These signals are too weak to confidently speak of a transient period, and we note them in this paper as a preliminary assessment of the period.
  
  For the transient J0609+1635, when all pulses were summed, weak (S/N < 3) peaks were recorded at a distance of 0.9494 s from the main peak. Upon re‑checking at ATNF, it was identified with a pulsar found a years earlier at LPA ((\citeauthor{Tyulbashev2017} \citeyear{Tyulbashev2017})) and subsequently confirmed in (\citeauthor{Parent2022} \citeyear{Parent2022}). We have excluded J0609+1635 from our RRAT list.
  
  The source J0813+21 was published as an RRAT in (\citeauthor{Tyulbashev2023} \citeyear{Tyulbashev2023}). In the ATNF catalog, this source is listed as a pulsar and was first noted in (\citeauthor{Sanidas2019} \citeyear{Sanidas2019}). We have removed it from our list of RRATs.
  
  The source J0933+32 was erroneously included in the RRAT list. It was previously discovered at LPA under the name J0935+33 ((\citeauthor{Tyulbashev2017} \citeyear{Tyulbashev2017})) and later confirmed at LOFAR ((\citeauthor{Sanidas2019} \citeyear{Sanidas2019})) a year later. We have removed this source from our RRAT list.
  
  RRAT J1105+0228, with a period P = 6.4031 s confirmed by timing, was detected in CHIME observations and published in a 2023 in (\citeauthor{Dong2023} \citeyear{Dong2023}). Only 4 pulses were detected in the LPA over 200 hours of observations. Two of them are clearly visible in the same dynamic spectrum (DM = 16.5 pc/cm$^3$), with a peak separation of 0.2873 s. Apparently, there is an impulse and a post‑impulse.
  
  The source J1304+1158 was discovered during a search for transients in (\citeauthor{Tyulbashev2022} \citeyear{Tyulbashev2022}) and has not been identified in ATNF and RRATalog. In the same 2022, an paper was published on the search for pulsars in Fermi LAT, which identified a new millisecond pulsar, J1304+12. Its coordinates in right ascension are 13$^h$04$^m$27$^s$ and in declination +12$^o$02$'$28$''$, and they match the coordinates of the detected transient within the error margin. The pulsar period is P = 0.00418 ms. Given that millisecond radio pulsars have previously been detected in observations at LPA due to their giant pulses (see, for example, (\citeauthor{Eldarov2026} \citeyear{Eldarov2026})), we expect that our RRAT is a millisecond pulsar discovered in the gamma‑ray range.
  
  The source J1326+33 (13$^h$26$^m$42$^s$; +33$^o 46'$) was discovered during a search for transients in 2018. The paper (\citeauthor{Sanidas2019} \citeyear{Sanidas2019}) provides several references to the source, the first of which dates back to 2014 ((\citeauthor{Stovall2014} \citeyear{Stovall2014})). However, we were unable to locate J1326+33 in these works. In the ATNF, the source appears to be identified with the source J1327+3423 (13$^h$27$^m$07.548659$^s$; +34$^o$23$'$37.67432$''$) and was published in (\citeauthor{McEwen2024} \citeyear{McEwen2024}). J1326+33 was detected by us via pulsed radiation, i.e., in LPA observations it is an RRAT. At the same time, in observations at high frequencies, it is a pulsar.
  
  For source J1502+28, the period turned out to be 2 times smaller than was indicated in the original paper. The period was refined in \citeauthor{Brylyakova2026} \citeyear{Brylyakova2026}.
  
  For the source J1605-07, the peak flux density of the strongest pulse is estimated to be $S_p$ = 707 Jy. The strongest pulse recorded up to this point was observed by us at the LPA for the well‑known pulsar B1133+16 (J1136+1551), and its $S_p$ = 408 Jy ((\citeauthor{Tyulbashev2018} \citeyear{Tyulbashev2018})). This makes RRAT J1605-07 one of the strongest sources in the sky.
  
  For source J1917+1723, the period estimate was obtained in this study.
  
  Source J1929+42 was published in (\citeauthor{Samodurov2022} \citeyear{Samodurov2022}) and appears to be an independent discovery of source J1931+4229, which was published in November 2021 ((\citeauthor{Good2021} \citeyear{Good2021})). The source’s declination coordinates, based on observations at LPA, are $\delta$ = 42$^o 40'$, and within the margin of error, they match the coordinates of the source discovered at CHIME. The dispersion measures are also close (DM = 51.25 pc/cm$^3$ and 50.98 pc/cm$^3$). The coordinates in right ascension differ by $2^m$, but the source does not go beyond the beam pattern of the LPA antenna in right ascension. The main problem is the differing periods. According to observations at the LPA, the period is P = 3.6375 s, while according to observations at the LOFAR station, P = 3.92103 s ((\citeauthor{McKenna2024} \citeyear{McKenna2024})). We rechecked our period value and found no errors.
  
  Transient J2146+2148 was found in the LPA data and published in 2018. It is identified, apparently, with the pulsar J2145+2158, published in 2020 based on the results of a reanalysis of the GBNCC survey. The sources have close coordinates in right ascension and declination and close values of the measure of dispersion (DM=43.9 pc/cm$^3$ and 44.1 pc/cm$^3$.
  
  The transient J2214+45 was first published in (\citeauthor{Samodurov2022} \citeyear{Samodurov2022}). In the ATNF, this source was published twice under different names: J2215+4524 ((\citeauthor{Dong2023} \citeyear{Dong2023})) and J2215+45 ((\citeauthor{McKenna2024} \citeyear{McKenna2024})) in papers from 2023 and 2024. Both papers provide timing for this source, but the difference in the periods begins at the fourth decimal place.
  
  For the transient J2359+06, when obtaining a pseudoprofile at a distance of 17.4274 s on both sides of the pulse peak, weak S/N $\approx$ 3 peaks are observed. We cannot assert that the transient’s period has been found, but the probability of determining a false period value appears to be low.
  
  	\begin{table*}
	\caption{Parameters of detected RRATs}
	\begin{tabular}{|c|c|c|c|c|c|c|c|}
\hline
Name/Name & P/P & DM/DM & $S_p$ & $W_{50}$  & N & Dist & \\
& s & pc/cm$^3$ & (Jy) & (ms)  &  & (kpc) & Ref\\
LPA/R & LPA/R & LPA/R &  &  &  &  & \\
\hline		
J0000+2023              & -/- & 3.5/- & 1.2 & 29.4 & 2 & 0.32 & \citeauthor{Tyulbashev2022} \citeyear{Tyulbashev2022}\\
J0018+3524              & -/- & 22.7/-  & 0.9 & 15.6 & 3 &  1.58& \citeauthor{Tyulbashev2022} \citeyear{Tyulbashev2022}\\ 
J0029+2431              &-/-  & 77.7/- & 1.1 & 43.1 & 6 &  20.41& \citeauthor{Tyulbashev2022} \citeyear{Tyulbashev2022}\\
J0030+3757              &-/-  &  5.8/- & 30.1 & 15.1 & $>10^1$ & 0.48 & - \\
J0034+27                &-/-  &   16.4/- & 1.0 & 14.5 & $>10^1$ & 1.14 & \citeauthor{Tyulbashev2024} \citeyear{Tyulbashev2024}\\
J0057+2306              &-/-  &   17.3/- & 4.4 & 17.0 & 6 & 2.04 & \citeauthor{Tyulbashev2022} \citeyear{Tyulbashev2022}\\
J0101+46                & 0.12493/-  &  65.2/- & 1.2 & 27.4 & $>10^1$ & 3.72 & \citeauthor{Eldarov2026} \citeyear{Eldarov2026}\\
J0125+3315              &-/-  &   20.4/- & 4.6 & 20.3 & 9 & 1.44 & \citeauthor{Tyulbashev2023} \citeyear{Tyulbashev2023}\\       
J0139+2010              &-/-  &   12.5/- & 3.0 & 21.9 & 9 & 0.84 & \citeauthor{Tyulbashev2022} \citeyear{Tyulbashev2022}\\
J0139+3310/J0139+3336   & 1.24928/1.24796* & 21.9/21.2 &  35.5 & 19.3 & $>10^3$ & 1.44 & \citeauthor{Tyulbashev2018ARep} \citeyear{Tyulbashev2018ARep}/\citeauthor{Michilli2018} \citeyear{Michilli2018}\\
J0149+29                & 2.654/- & 36.5/- & 0.8 & 11.0 & $>10^1$ &  3.10& \citeauthor{Tyulbashev2023} \citeyear{Tyulbashev2023}\\
J0241-0259              &-/-  & 19.4/- & 2.7 & 38.5 &  4 & 1.22 & \citeauthor{Tyulbashev2022} \citeyear{Tyulbashev2022}\\
J0249+52                &-/-  &   27.6/- & 4.5 & 30.1 & $>10^1$ & 1.40 & \citeauthor{Samodurov2023} \citeyear{Samodurov2023}\\
J0305+4001              & 3.036/- & 22.5/- & 5.0 & 31.0 &  $>10^1$ & 1.35 & \citeauthor{Tyulbashev2018} \citeyear{Tyulbashev2018}\\
J0313+36                &-/-  & 20.8/-  & 1.4 & 12.0 & 3 & 1.22 & \citeauthor{Tyulbashev2022} \citeyear{Tyulbashev2022}\\
J0318+1341/J0317+1328   & 1.9739/1.9743* & 12.7/12.7 & 19.0 & 13.1 & $>10^3$ & 0.74 & \citeauthor{Tyulbashev2018} \citeyear{Tyulbashev2018}/\citeauthor{Michilli2018} \citeyear{Michilli2018}\\
J0408+28                & 2.92/- & 2.6/- & 1.92 & 12.4 &  $>10^1$ & 0.16 & \citeauthor{Tyulbashev2022} \citeyear{Tyulbashev2022}\\
J0440+35                & 2.23/- & 2.6/- & 14.0 & 21.0 & $>10^1$ & 0.24 & \citeauthor{Tyulbashev2022} \citeyear{Tyulbashev2022}\\
J0452+1651              &-/-  &   19.0/- & 3.1 & 12.5 & 7 & 1.02 & \citeauthor{Tyulbashev2018} \citeyear{Tyulbashev2018}\\
J0455+1642              &-/-  &   34.6/- & 2.4 & 17.9 & 3 & 1.71 & \citeauthor{Tyulbashev2022} \citeyear{Tyulbashev2022}\\
J0534+3407              & -/2.1130*  & 23.6/- & 3.5 & 22.9 & $>10^1$ & 0.83 & \citeauthor{Tyulbashev2018} \citeyear{Tyulbashev2018}/\citeauthor{Andrianov2026} \citeyear{Andrianov2026}\\
J0601+38                &-/-  &   20.9/- & 1.9 & 15.0 & 1 & 1.03 & \citeauthor{Tyulbashev2022} \citeyear{Tyulbashev2022}\\
J0625+1730              & -/2.5184* & 61.5/- & 4.0 & 30.5 & $>10^1$ & 1.85 & \citeauthor{Tyulbashev2018} \citeyear{Tyulbashev2018}/\citeauthor{Andrianov2026} \citeyear{Andrianov2026}\\
J0630+23                &-/-  & 12.4/- & 20.2 & 28.9 & $>10^1$ & 0.64 & \citeauthor{Tyulbashev2022} \citeyear{Tyulbashev2022}\\
J0640+0744/J0640+07     &-/2.3463*  & 52.9/52 & 6.7 & 32.1 & $>10^1$ & 1.51 & \citeauthor{Tyulbashev2018} \citeyear{Tyulbashev2018}/\citeauthor{Zhou2023} \citeyear{Zhou2023}\\
J0642+30                & 1.4114/- & 39.5/- & 1.4 & 21.8 & 5 & 1.67 & \citeauthor{Tyulbashev2023} \citeyear{Tyulbashev2023}\\
J0744+55/J0746+5514     &-/2.8936* & 9.9/10.31 & 5.9 & 20.6 & $>10^1$ & 0.62 & \citeauthor{Samodurov2023} \citeyear{Samodurov2023}/\citeauthor{McKenna2024} \citeyear{McKenna2024}\\
J0803+3410             &-/-  & 33.4/- & 2.1 & 19.4 & $>10^1$ & 2.3 & \citeauthor{Tyulbashev2018} \citeyear{Tyulbashev2018}\\
J0812+8626            &-/-  & 40.2/- & 1.5 & 25.2 & 2 & 3.51 & \citeauthor{Tyulbashev2021} \citeyear{Tyulbashev2021}\\
J0841+46              & -/-  & 7.2/- & 1.4 & 24.6 & $>10^1$ & 0.45 & \citeauthor{Eldarov2025} \citeyear{Eldarov2025}\\
J0939+45/J0939+45   &-/-  & 17.5/17.45 & 6.6 & 19.7 & $>10^1$ & 1.18 & \citeauthor{Samodurov2022} \citeyear{Samodurov2022}/\citeauthor{McKenna2024} \citeyear{McKenna2024}\\
J0944+2222            &-/-  & 3.3/- & 12.0 & 13.0 & 2 & 0.26 & \citeauthor{Tyulbashev2022} \citeyear{Tyulbashev2022}\\
J1005+3015/J1006+3015  & -/3.0664* & 17.3/18.1 & 16.9 & 22.0 & $>10^2$ & 1.26 & \citeauthor{Tyulbashev2018ARep} \citeyear{Tyulbashev2018ARep}/\citeauthor{McKenna2024} \citeyear{McKenna2024}\\
J1030+3832              &-/- & 21.8/- & 1.4 & 13.4 & $>10^1$ & 1.77 & \citeauthor{Tyulbashev2022} \citeyear{Tyulbashev2022}\\
J1037+3228              &-/-  & 19.9/- & 0.7 & 11.2 & 3 & 1.57 & \citeauthor{Tyulbashev2022} \citeyear{Tyulbashev2022}\\
J1104+14                &-/-  & 23.2/- & 3.1 & 24.1 & 3 & 1.98 & \citeauthor{Tyulbashev2022} \citeyear{Tyulbashev2022}\\
J1132+0921/J1130+0921  & -/4.7966* & 22.7/21.0 & 7.4 & 31.7 & $>10^1$  & 1.72 & \citeauthor{Tyulbashev2018} \citeyear{Tyulbashev2018}/\citeauthor{Dong2023} \citeyear{Dong2023}\\        
J1132+2515/J1132+2513   & 0.9994/1.0020 & 24.0/24.2 & 5.0 & 20.0 & $>10^1$ & 7.71 & \citeauthor{Tyulbashev2018} \citeyear{Tyulbashev2018}/\citeauthor{Sanidas2019} \citeyear{Sanidas2019}\\
J1157+25              & -/- & 8.9/- & 58.6 & 15.2 & 2 & 0.97 & \citeauthor{Tyulbashev2022} \citeyear{Tyulbashev2022}\\
J1218+47/J1218+47     & -/- & 19.4/20.1 & 5.9 & 22.9 & $>10^1$ & 1.88 & \citeauthor{Samodurov2022} \citeyear{Samodurov2022}/\citeauthor{McKenna2024} \citeyear{McKenna2024}\\
J1304+1158            & -/- & 18.6/- & 2.1 & 37.8 & 5 & 1.32 & \citeauthor{Tyulbashev2022} \citeyear{Tyulbashev2022}\\
J1312+39              & -/- & 12.5/- & 59.8 & 17.00 & $>10^1$ & 1.163 & \citeauthor{Tyulbashev2023} \citeyear{Tyulbashev2023}\\
J1326+33              & 0.0415/0.04151* & 3.7/4.18 & 1.6 & 16.8 & 3 & 0.53 & \citeauthor{Tyulbashev2018} \citeyear{Tyulbashev2018}/\citeauthor{McEwen2024} \citeyear{McEwen2024}\\
J1329+1349            & -/- & 12.4/12.36 & 17.4 & 21.4 & $>10^1$ & 1.09 & \citeauthor{Tyulbashev2018ARep} \citeyear{Tyulbashev2018ARep}/\citeauthor{McKenna2024} \citeyear{McKenna2024}\\
J1336+3346/J1336+3414 & 1.5116/1.5066* & 8.5/8.5 & 5.3 & 17.2 & $>10^1$ & 0.80 & \citeauthor{Tyulbashev2018ARep} \citeyear{Tyulbashev2018ARep}/\citeauthor{McKenna2024} \citeyear{McKenna2024}\\
J1346+0622            & -/- & 7.3/- & 8.7 & 23.6 & $>10^1$ & 0.88 & \citeauthor{Tyulbashev2018} \citeyear{Tyulbashev2018}\\
J1400+2127/J1400+2125  & -/1.8555* & 9.0/11.2 & 30.2 & 24.9 & $>10^2$ & 1.13 & \citeauthor{Tyulbashev2018} \citeyear{Tyulbashev2018}/\citeauthor{McKenna2024} \citeyear{McKenna2024}\\
J1404+14              & -/- & 13.3/13 & 8.0 & 14.7 & $>10^2$ & 1.28 & \citeauthor{Tyulbashev2022} \citeyear{Tyulbashev2022}\\
J1409+31              & -/- & 8.0/- & 0.49 & 15.0 & 8 & 0.77 & \citeauthor{Tyulbashev2023} \citeyear{Tyulbashev2023}\\
J1432+09              & -/- & 14.0/- &  2.7 & 20.5 & 1 & 1.37 & \citeauthor{Tyulbashev2024} \citeyear{Tyulbashev2024}\\
J1438+0130            & -/- & 13.2/- & 4.0 & 13.8 & 3 & 1.23 & \citeauthor{Tyulbashev2022} \citeyear{Tyulbashev2022}\\
J1502+2813            & 1.8864/- & 11.6/- & 5.9 & 28.3 & $>10^3$ & 1.47 & \citeauthor{Tyulbashev2018} \citeyear{Tyulbashev2018}\\
J1516+27              & 1.125/- & 14.5/- & 9.6 & 15.1 & $>10^1$  & 1.51 & \citeauthor{Tyulbashev2023} \citeyear{Tyulbashev2023}\\
J1530+00              & -/- & 13.4/- & 5.8 & 15.0 & 7 & 1.18 & \citeauthor{Tyulbashev2022} \citeyear{Tyulbashev2022}\\
J1545+0208            & -/- & 9.1/- & 14.6 & 15.4 & 1 & 0.93 & \citeauthor{Tyulbashev2022} \citeyear{Tyulbashev2022}\\
J1550+0943            & -/-  & 21.3/- & 4.3 & 15.8 &  $>10^1$ & 1.83 & \citeauthor{Logvinenko2020} \citeyear{Logvinenko2020}\\
J1555+0108/J1555+01   & -/0.577 & 18.5/18 & 4.2 & 14.0 & 5 & 1.47 & \citeauthor{Tyulbashev2018ARep} \citeyear{Tyulbashev2018ARep}/\citeauthor{deRuiter2026} \citeyear{deRuiter2026}\\
J1605-07              & 1.8114/-  & 4.8/- & 707.0 & 23.5 & $>10^1$  & 0.63 & \citeauthor{Tyulbashev2022} \citeyear{Tyulbashev2022}\\
J1628+0410            & -/- & 4.3/- & 3.9 & 16.8 & 4 & 0.63 & \citeauthor{Tyulbashev2022} \citeyear{Tyulbashev2022}\\
J1710+27              & -/- & 17.5/- & 1.7 & 13.3 & $>10^1$ & 1.46 & \citeauthor{Tyulbashev2023} \citeyear{Tyulbashev2023}\\
J1732+2700              & -/- & 34.7/- & 2.3 & 26.2 & $>10^2$ & 2.88 & \citeauthor{Tyulbashev2018} \citeyear{Tyulbashev2018}\\
J1749+00              & -/- & 4.4/- & 6.3 & 13.9 & 3 & 0.58 & \citeauthor{Tyulbashev2022} \citeyear{Tyulbashev2022}\\
J1753+0246              & -/- & 27.8/- & 6.3 & 17.1 & 5 & 1.57 & \citeauthor{Tyulbashev2022} \citeyear{Tyulbashev2022}\\
J1758+0246              & -/- & 54.9/- & 3.4 & 13.2 & 1 & 2.82 & \citeauthor{Tyulbashev2022} \citeyear{Tyulbashev2022}\\
\hline
\end{tabular}
\end{table*}
\begin{table*}
\contcaption{Parameters of detected RRATs}
\tablehead{}
\tabletail{\hline}
\begin{tabular}{|c|c|c|c|c|c|c|c|}
\hline
J1826-08              & 0.3873/- & 19.9/20 & 6.7 & 15.9 & $>10^1$ & 1.02 & \citeauthor{Tyulbashev2022} \citeyear{Tyulbashev2022}\\ 
J1830+18              & -/- & 57.6/58 & 4.6 & 23.0 & $>10^1$ & 3.84 & \citeauthor{Tyulbashev2022} \citeyear{Tyulbashev2022}\\
J1841-0448            & -/- & 28.7/29 & 6.9 & 21.3 & 3 & 1.58 & \citeauthor{Tyulbashev2018} \citeyear{Tyulbashev2018}\\
J1848+1516            & -/2.2337* & 76.9/77.4 & 11.0 & 39.0 & $>10^2$ & 4.68 & \citeauthor{Tyulbashev2018} \citeyear{Tyulbashev2018}/\citeauthor{Michilli2018} \citeyear{Michilli2018}\\
J1917+1723            & 0.4247/- & 36.1/- & 8.2 & 26.7 & $>10^1$ & 3.82 & \citeauthor{Tyulbashev2018} \citeyear{Tyulbashev2018}\\
J1929+42/J1931+4229   & 3.6375/3.92103* & 51.3/50.98 & 7.1 & 35.5 & $>10^2$ & 3.8 & \citeauthor{Samodurov2022} \citeyear{Samodurov2022}/\citeauthor{McKenna2024} \citeyear{McKenna2024}\\
J1930+0104            & -/- & 42.1/- & 9.0 & 29.5 & 1 & 2.31 & \citeauthor{Tyulbashev2018} \citeyear{Tyulbashev2018}\\
J1943+09              & -/- & 46.0/- & 8.6 & 27.5 & 2 & 2.99 & \citeauthor{Tyulbashev2022} \citeyear{Tyulbashev2022}\\
J2002+13              & -/- & 5.0/- & 3.6 & 15.3 & 4 & 0.48 & \citeauthor{Tyulbashev2024} \citeyear{Tyulbashev2024}\\
J2007+13              & -/- & 67.4/- & 4.8 & 43.3 & 1 & 4.52 & \citeauthor{Tyulbashev2022} \citeyear{Tyulbashev2022}\\
J2016-07              & -/- & 24.7/- & 13.4 & 23.1 & 3 & 1.60 & \citeauthor{Tyulbashev2022} \citeyear{Tyulbashev2022}\\
J2019-07              & -/- & 18.3/- & 2.8 & 12.8 & 5 & 1.63 & \citeauthor{Tyulbashev2024} \citeyear{Tyulbashev2024}\\
J2047+1259            & 2.925/- &36.0/- & 2.4 & 13.3 & 1 & 2.67 & \citeauthor{Logvinenko2020} \citeyear{Logvinenko2020}\\
J2052+1308/J2051+1248  & -/0.5532* & 42.0/43.4 & 3.8 & 20.1 & 9 & 3.25 & \citeauthor{Tyulbashev2018} \citeyear{Tyulbashev2018}/\citeauthor{Sanidas2019} \citeyear{Sanidas2019}\\
J2053+50              & -/- & 15.6/- & 5.7 & 24.3 & 5 & 1.35 & \citeauthor{Eldarov2025} \citeyear{Eldarov2025}\\
J2105+1917/J2105+19   & 3.5354/3.5297* & 34.5/34.5 & 10.2 & 23.8 & $>10^2$ & 2.63 & \citeauthor{Tyulbashev2018} \citeyear{Tyulbashev2018}/\citeauthor{McKenna2024} \citeyear{McKenna2024}\\
J2107-0610            & -/- & 13.8/- & 68.4 & 10.5 & 4 & 1.00 & \citeauthor{Tyulbashev2022} \citeyear{Tyulbashev2022}\\ 
J2107+2606            & -/- & 8.7/- & 1.7 & 15.3 & $>10^1$ & 0.92 & \citeauthor{Tyulbashev2018} \citeyear{Tyulbashev2018}\\ 
J2109+5058            & 0.4951/- & 18.5/- & 60.0  & 18.0& $>10^2$& 1.59& \citeauthor{Eldarov2026} \citeyear{Eldarov2026}\\
J2114+32              & 0.597/- & 25.5/- & 2.0 & 20.7 & $>10^1$ & 2.16 & \citeauthor{Tyulbashev2023} \citeyear{Tyulbashev2023}\\
J2119+40              & -/- & 72.6/- & 45.7 & 32.7 & 4 & 4.23 & \citeauthor{Tyulbashev2022} \citeyear{Tyulbashev2022}\\
J2135+3032            & -/- & 66.4/- & 1.8 & 38.0 & 2 & 5.16 & \citeauthor{Tyulbashev2018} \citeyear{Tyulbashev2018}\\
J2146+2148/J2145+2158 & -/1.419* & 43.9/44.1 & 5.5 & 27.3 & $>10^1$ & 3.51 & \citeauthor{Tyulbashev2018} \citeyear{Tyulbashev2018}/\citeauthor{McEwen2020} \citeyear{McEwen2020}\\
J2202+2147/J2202+21   & 1.3617/1.3583* & 18.2/17.74 & 26.7 & 23.2  & $>10^3$ & 1.41 & \citeauthor{Tyulbashev2018} \citeyear{Tyulbashev2018}/\citeauthor{Sanidas2019} \citeyear{Sanidas2019}\\
J2205+2244              & -/- & 23.5/- & 5.2 & 29.0 & $>10^1$ & 1.86 & \citeauthor{Tyulbashev2018} \citeyear{Tyulbashev2018}\\
J2210+2118/J2209+22   & -/1.7769* & 45.0/46.3 & 3.4 & 26.8 & 4 & 4.52 & \citeauthor{Tyulbashev2018} \citeyear{Tyulbashev2018}/\citeauthor{Sanidas2019} \citeyear{Sanidas2019}\\
J2214+45/J2215+4524  & 2.7234/2.7231* & 19.5/18.59 & 15.5 & 20.7 & $>10^3$ & 1.59 & \citeauthor{Samodurov2022} \citeyear{Samodurov2022}/\citeauthor{Dong2023} \citeyear{Dong2023}\\
J2251+14              & -/- & 10.2/- & 5.2 & 38.4 & 5 & 0.79 & \citeauthor{Tyulbashev2022} \citeyear{Tyulbashev2022}\\
J2337-04             & -/- & 15.3/- & 2.83 & 12.6 & 8 & 1.06 & \citeauthor{Tyulbashev2022} \citeyear{Tyulbashev2022}\\   
J2359+06             & 17.4274/- & 19.8/- & 6.3 & 35.9 & $>10^1$ & 1.50 & \citeauthor{Tyulbashev2022} \citeyear{Tyulbashev2022}\\
J0102+5356 & -/0.3543 & 55.62 & 6.9 & 31.4 & $>10^2$ &2.64 & \citeauthor{Karako2015} \citeyear{Karako2015}\\
J0121+5329 & -/2.7248 & 91.38 & <3.0 & - & 0 &4.84 & \citeauthor{Good2021} \citeyear{Good2021}\\
J0156+0402 & -/1.3591 & 27.5 & 2.2 & 18.6 & 2 & 2.59& \citeauthor{Deneva2016} \citeyear{Deneva2016}\\
J0219-0610 & -/1.8787 & 8.46 & 2.0 & 23.2 & 1 & 0.54& \citeauthor{Turner2025} \citeyear{Turner2025}\\
J0441-0418 & -/-    & 20.0 & 1.7 & 14.8 & 2 & 1.27& \citeauthor{Karako2015} \citeyear{Karako2015}\\
J0447-0435 & -/2.1882 & 29.8 & <6.2	 & - & 0 & 2.07& \citeauthor{Karako2015} \citeyear{Karako2015}\\
J0513-0418 & -/-    & 18.5 & <6.1 & - & 0 &1.12 & \citeauthor{Karako2015} \citeyear{Karako2015}\\
J0544+2050 & -/0.924/- & 56.9 & 7.8 & 39.6 & 5 & 1.69& \citeauthor{Deneva2016} \citeyear{Deneva2016}\\
J0545-0310 & -/1.0739 & 67.2 & <4.2 & - & 0 & 2.81& \citeauthor{Karako2015} \citeyear{Karako2015}\\
J0550+0951 & -/1.745  & 86.6 & <3.1 & - & 0 &2.65 & \citeauthor{Deneva2016} \citeyear{Deneva2016}\\
J0614-0329 & -/0.136  & 17.9 & <6.2 & - & 0 & 0.58& \citeauthor{Karako2015} \citeyear{Karako2015}\\
J0623+1536 & -/2.6385 & 92.7 & <3.0 & - & 0 & 2.19& \citeauthor{Patel2018} \citeyear{Patel2018}\\
J0628+0909 & -/1.2414 & 88.3 & <3.0 & - & 0 & 2.24& \citeauthor{Cordes2006} \citeyear{Cordes2006}\\
J0630+1933 & -/1.2487 & 47.2 & <4.8 & - & 0 & 1.71& \citeauthor{Deneva2016} \citeyear{Deneva2016}\\
J0653-0616 & -/0.79   & 83.7 & <3.8 & - & 0 & 2.63& \citeauthor{Dong2023} \citeyear{Dong2023}\\
J0741+1703 & -/1.73   & 44.3 & <5.1 & - & 0 &2.53 & \citeauthor{Dong2023} \citeyear{Dong2023}\\
J0957-0617 & -/1.7237 & 26.95 & <6.9 & - & 0 & 1.93& \citeauthor{Karako2015} \citeyear{Karako2015}\\
J1010+1551 & -/-    & 42 & <4.8 & - & 0 &12.16 & \citeauthor{Deneva2013} \citeyear{Deneva2013}\\
J1059-0102 & -/-    & 18.7 & 1.9 & 11.2 & 2 & 1.31& \citeauthor{Karako2015} \citeyear{Karako2015}\\
J1105+0228 & -/6.4031 & 16.5 & 2.0 & 13.7 & 4 & 1.15& \citeauthor{Dong2023} \citeyear{Dong2023}\\
J1243-0435 & -/4.8677& 12.0 &  4.4 & 29.5 & $>10^1$ &0.86 & \citeauthor{Tian2025} \citeyear{Tian2025}\\
J1252+5342 & -/0.2201 & 20.70 & 0.6 & 13.4 & 1 &1.76 & \citeauthor{Good2021} \citeyear{Good2021}\\
J1332-0326 & -/1.1064 & 27.1 & <5.6 & - & 0 & 3.13& \citeauthor{Karako2015} \citeyear{Karako2015}\\
J1354+2453 & -/0.8511 & 20.0 & 1.2 & 16.9 & 5 & 2.34& \citeauthor{Karako2015} \citeyear{Karako2015}\\        
J1433+0028 & -/-    & 23 & <6.5 & - & 0 & 2.25& \citeauthor{Deneva2013} \citeyear{Deneva2013}\\
J1541+4703 & 0.2748/0.2777 & 19.4 & 3.1 & 20.0 & $>10^1$ &1.56 & \citeauthor{Dong2023} \citeyear{Dong2023}\\
J1554+1804 & -/-    & 24 & 1.9 & 21.1 & 10 &2.41 & \citeauthor{Deneva2013} \citeyear{Deneva2013}\\       
J1603+1851 & -/0.503  & 29.7 & 2.9 & 21.9 & 2 & 3.43& \citeauthor{Deneva2013} \citeyear{Deneva2013}\\     
J1611-0128 & -/1.2969 & 27.21 & 0.5 & 12.8 & 2 & 1.86& \citeauthor{Karako2015} \citeyear{Karako2015}\\
J1623-0841 & -/0.5030 & 59.79 &<4.1 & - & 0 &1.46 & \citeauthor{Boyles2013} \citeyear{Boyles2013}\\
J1656+0026 & -/1.4979 & 46.9 & <4.9 & - & 0 & 3.25& \citeauthor{Deneva2013} \citeyear{Deneva2013}\\
J1717+0305 & -/3.9016 & 25.26 & 10.7 & 32.0 & 6 &1.58 & \citeauthor{Deneva2013} \citeyear{Deneva2013}\\  
J1720+0040 & -/3.3569 & 46.0 & 76.9 & 54.3 & 1 &2.70 & \citeauthor{Deneva2013} \citeyear{Deneva2013}\\
J1828+0157 & -/1.90397& 32.1 & 4.9 & 11.2 & 5 &1.60 & \citeauthor{Han2025} \citeyear{Han2025}\\
J1828-0038 & -/2.426  & 70 & <3.6 & - & 0 & 2.28& \citeauthor{Zhou2023} \citeyear{Zhou2023}\\
J1838+5051 & -/2.5772 & 21.81 & 1.8 & 12.5 & $>10^1$ &1.73 & \citeauthor{Good2021} \citeyear{Good2021}\\ 
J1850+1532 & -/1.3840 & 25 & 3.4 & 11.5 & $>10^1$ &1.92 & \citeauthor{Burke2010} \citeyear{Burke2010}\\
\hline
\end{tabular}
\end{table*}
\begin{table*}
\contcaption{Parameters of detected RRATs}
\tablehead{}
\tabletail{\hline}
\begin{tabular}{|c|c|c|c|c|c|c|c|}
\hline
J1909+0641 & -/0.7418 & 36.7 & 8.3 & 22.4 & 2 & 2.22& \citeauthor{Nice2013} \citeyear{Nice2013}\\       
J1911+0906 & -/16.9259& 24.3 & 9.9 & 13.5 & $>10^1$ &1.72 & \citeauthor{Han2025} \citeyear{Han2025}\\      
J1911+1440 & -/0.5825 & 87.2 &<3.1 & - & 0 &5.73 & \citeauthor{Han2025} \citeyear{Han2025}\\
J1924+1734 & -/-    & 49 & 4.1 & 14.3 & 3 &4.17 & \citeauthor{Zhou2023} \citeyear{Zhou2023}\\        
J1927+1126 & -/5.8893 & 55.2 & 7.4 & 13.2 & 1 &3.06 & \citeauthor{Han2025} \citeyear{Han2025}\\        
J1929+1155 & -/3.2169 & 81.2 & <3.2 & - & 0 &4.14 & \citeauthor{Doskoch2026} \citeyear{Doskoch2026}\\
J1938+1748 & -/7.1060 & 56 & 4.4 & 19.0 & 2 &3.51 & \citeauthor{Zhou2023} \citeyear{Zhou2023}\\     
J1940+2203 & -/11.906 & 59 & 4.6 & 12.3 & 1 &4.14 & \citeauthor{Zhou2023} \citeyear{Zhou2023}\\
J1945+2357 & -/4.7176 & 87.5 & <3.2 & - & 0 &5.01 & \citeauthor{Deneva2009} \citeyear{Deneva2009}\\
J2007+2021 & -/4.634  & 67 & <3.9 & - & 0 & 4.56& \citeauthor{Karako2015} \citeyear{Karako2015}\\
J2033+0042 & -/5.0134 & 37.8 &<5.2 & - & 0 &2.63 & \citeauthor{Burke2010} \citeyear{Burke2010}\\
J2129+4106 & -/3.2607 & 73.5 & <3.6 & - & 0 & 4.32& \citeauthor{Han2025} \citeyear{Han2025}\\
J2218+2902 & -/17.4349& 55.8 & 0.9 & 18.2 & 1 & 5.84& \citeauthor{Turner2025} \citeyear{Turner2025}\\           
J2355+1523 & -/1.0944 & 26.92 & 10.0 & 24.0 & $>10^1$ &2.26 & \citeauthor{Dong2023} \citeyear{Dong2023}\\
		\hline
\end{tabular}
\end{table*}


\end{document}